\documentclass{aastex701}

\usepackage{natbib}
\usepackage[english]{babel}
\usepackage{amsmath}
\usepackage{subcaption}
\usepackage{graphicx}
\usepackage{booktabs}
\usepackage{rotating}
\usepackage{longtable}
\usepackage{multirow}

\begin{document}

\title{Gaia DR3-based Astrometric Recalibration of CatWISE2020. I. Tile-level Positional Corrections}

\author{Keyu Zhu}
    \affiliation{Shanghai Astronomical Observatory, Chinese Academy of Sciences, Shanghai 200030, China}
    \affiliation{University of Chinese Academy of Sciences, Beijing 100049, China}
    \email{zhukeyu@shao.ac.cn}
\author{Shilong Liao}
    \affiliation{Shanghai Astronomical Observatory, Chinese Academy of Sciences, Shanghai 200030, China}
    \affiliation{University of Chinese Academy of Sciences, Beijing 100049, China}
    \email{shilongliao@shao.ac.cn}
    \correspondingauthor{Shilong Liao, shilongliao@shao.ac.cn}
\author{Zhenghong Tang}
    \affiliation{Shanghai Astronomical Observatory, Chinese Academy of Sciences, Shanghai 200030, China}
    \affiliation{University of Chinese Academy of Sciences, Beijing 100049, China}
    \email{zhtang@shao.ac.cn}
\author{Yanzhen Hao}
    \affiliation{Shanghai Astronomical Observatory, Chinese Academy of Sciences, Shanghai 200030, China}
    \affiliation{University of Chinese Academy of Sciences, Beijing 100049, China}
    \email{haoyanzhen@shao.ac.cn}
\author{Ye Ding}
    \affiliation{Shanghai Astronomical Observatory, Chinese Academy of Sciences, Shanghai 200030, China}
    \affiliation{University of Chinese Academy of Sciences, Beijing 100049, China}
    \email{yeding@shao.ac.cn}
\author{Qiqi Wu}
    \affiliation{Shanghai Astronomical Observatory, Chinese Academy of Sciences, Shanghai 200030, China}
    \affiliation{University of Chinese Academy of Sciences, Beijing 100049, China}
    \email{wuqiqi@shao.ac.cn}
\author{Shangyu Wen}
    \affiliation{Shanghai Astronomical Observatory, Chinese Academy of Sciences, Shanghai 200030, China}
    \affiliation{University of Chinese Academy of Sciences, Beijing 100049, China}
    \email{shangyuwen@shao.ac.cn}
\author{Qi Xu}
    \affiliation{Shanghai Astronomical Observatory, Chinese Academy of Sciences, Shanghai 200030, China}
    \affiliation{University of Chinese Academy of Sciences, Beijing 100049, China}
    \email{qixu@shao.ac.cn}
\author{Zhensen Fu}
    \affiliation{Shanghai Astronomical Observatory, Chinese Academy of Sciences, Shanghai 200030, China}
    \email{fuzhensen@shao.ac.cn}
\author{Zhaoxiang Qi}
    \affiliation{Shanghai Astronomical Observatory, Chinese Academy of Sciences, Shanghai 200030, China}
    \affiliation{University of Chinese Academy of Sciences, Beijing 100049, China}
    \email{zxqi@shao.ac.cn}

\begin{abstract}
The CatWISE2020 catalog is a deep all-sky mid-infrared one whose astrometry is a hybrid of the pre-hibernation AllWISE/2MASS-based and post-reactivation NEOWISE/UCAC4 WCS. The tile-level corrections published with the catalog are referenced to Gaia DR2 and describe a single shift per tile, which absorbs the tile-scale offsets. We present a sliding least-squares plate-constant recalibration of CatWISE2020 positions onto Gaia DR3. Across the $18{,}240$ unWISE full-depth tiles the method fits a local plate-constant model on a $9\times9$ grid to quasars, including Galactic-plane candidates, and high-quality stars, using robust weighted least squares. The median per-tile bias falls from $50.08$ to $1.68$~mas and the median per-source residual from $-5.95$ to $-1.35$~mas in RA and $+15.65$ to $-1.75$~mas in Dec, while the intrinsic random-error floor is preserved. For $14 < W_1 < 16$~mag the binned median bias stays below $1.8$~mas and grows to several milliarcseconds at fainter magnitudes, predominantly at low Galactic latitude. A vector spherical harmonic decomposition shows the global glide ($\ell=1$ spheroidal) falling from $94.83$ to $11.56$~mas and the global rotation ($\ell=1$ toroidal) from $40.54$ to $8.28$~mas, the residual rotation being largest at low Galactic latitude. Quasars are key to this anchoring: tiles without them show a $4.11$~mas median residual, against $1.34$~mas in tiles with $>100$ quasars. The recalibrated positions and diagnostics will be made publicly available, providing a direct bridge between the mid-infrared and optical reference frames.
\end{abstract}


\section{Introduction} \label{sec:intro}

The Wide-field Infrared Survey Explorer (WISE) and its NEOWISE extension have mapped the entire sky at 3.4 and 4.6~$\mu$m (W1 and W2) over a baseline of more than a decade \citep{Wright2010, Mainzer2014}. The resulting CatWISE2020 catalog \citep{Marocco2021}, which supersedes the CatWISE Preliminary Catalog \citep{Eisenhardt2020}, is deep, all-sky, and sensitive to cool and dust-obscured sources, and has become a reference for studies ranging from the coldest brown dwarfs and nearby ultra-cool objects \citep{Meisner2020, Kota2022}, through cosmology with million-quasar samples \citep{Secrest2021}, to AGN and quasar clustering \citep{Tiwari2023}.

The astrometry of CatWISE2020, however, is a hybrid of two astrometric systems, both referenced to 2MASS: the released pre-hibernation AllWISE images carry no correction for the proper motions of the 2MASS reference stars, whereas the post-reactivation NEOWISE images do, using proper motions from UCAC4 \citep{Zacharias2013, Eisenhardt2020, Marocco2021}. \citet{Marocco2021} later found that the AllWISE-epoch world coordinate system (WCS) adjustment had not been applied to the twelve epoch coadds used for CatWISE2020, so the two pre-hibernation epochs remain on the unadjusted system, and the catalog exhibits tile-dependent offsets relative to Gaia DR2. The corrections tabulated with the catalog are constant shifts per tile and therefore do not model position-dependent systematics within a tile. \citet{Wang2025} instead constructed an infrared reference frame by fitting a global and low-order vector spherical harmonic (VSH) model. Both approaches describe the frame at sky-wide scales, whereas the residual systematics also vary within a tile. Gaia DR3 provides an independent absolute reference \citep{GaiaCollaboration2023, Lindegren2021}, and anchoring CatWISE2020 directly to the Gaia Celestial Reference Frame 3 (Gaia-CRF3) would link the mid-infrared frame to the optical reference frame without an intermediate step. Such an anchoring requires a model that resolves spatially varying systematics rather than a single global transformation.

We therefore fit a local plate-constant model on a $9\times9$ grid within each tile, with position-dependent terms up to third order and explicit magnitude and color terms. The model is solved by robust weighted least squares, using quasars, including Galactic-plane candidates, and high-quality stars as references. Each source enters the fit at most once per tile and receives a single classification, so no source is counted twice within a tile. Predicted positions follow from bilinear interpolation of the four neighboring grid models and a fine correction based on nearby reference stars. The correction thus varies across each tile while remaining tied to the Gaia frame.

We apply this model to all $18{,}240$ CatWISE2020 tiles. The resulting positions are tested against independent quasars and non-reference sources, their remaining global and local systematics are quantified with a vector spherical harmonic decomposition, and the recalibrated table is released together with the diagnostics of local reliability. Section~\ref{sec:data} describes the data and reference samples, Section~\ref{sec:method} the model, Sections~\ref{sec:results} and~\ref{sec:validation} the results and validation, Section~\ref{sec:catalog} the data release, and Section~\ref{sec:discussion} the discussion and conclusions.

\section{Data and Reference Samples} \label{sec:data}
\subsection{CatWISE2020 and the unWISE Tile System} \label{subsec:catwise}

CatWISE2020 is an all-sky mid-infrared catalog derived from WISE and NEOWISE data at 3.4 and 4.6~$\mu$m (W1 and W2) collected between 2010 and 2018, containing approximately $1.89 \times 10^{9}$ sources \citep{Marocco2021}. Compared with the CatWISE Preliminary Catalog \citep{Eisenhardt2020}, it uses an updated unWISE detection list \citep{Meisner2019} based on the \texttt{crowdsource} algorithm \citep{Schlafly2019} and adds two years of survey data. The catalog reaches a 90\% completeness depth of W1~$= 17.7$~mag and W2~$= 17.5$~mag, and its positions and proper motions are derived from twelve unWISE epoch coadds spanning 2010--2018. Relative to Gaia DR2, the position differences approach a floor of $\sim35$~mas for bright sources, and the motion accuracy ranges from $\sim20$ to $100$~mas~yr$^{-1}$ for sources at $W1 = 15$--$17$~mag \citep[their Fig.~13]{Marocco2021}.

The catalog is organized into $18{,}240$ overlapping tiles of approximately $1.56^{\circ}$ on a side. Each tile is identified by a \texttt{coadd\_id} encoded in the first eight characters of the \texttt{source\_id}. We use the full-depth \texttt{tbl} files without re-centering or source extraction, so the pixel coordinates \texttt{wx} and \texttt{wy} are tied to the J2015.4 frame (MJD 57170) of the \texttt{ra\_pm} and \texttt{dec\_pm} columns. The recalibration model operates directly on \texttt{wx} and \texttt{wy}; the equatorial coordinates \texttt{ra\_pm} and \texttt{dec\_pm} are used only for cross-matching with Gaia and computing residuals. Positional uncertainties, W1/W2 magnitudes, and signal-to-noise ratios enter the weighting and the sample selection. CatWISE2020 does not provide parallaxes, so no parallax term enters our model. Astrometric performance degrades in crowded regions, and resolved galaxies can be split into multiple detections; both effects are handled in Section~\ref{subsec:xmatch}.

\citet{Marocco2021} provided tile-by-tile median corrections relative to Gaia DR2, and our sliding model absorbs both tile-scale and intra-tile systematics directly onto Gaia-CRF3 without applying the corrections in advance.

\subsection{Gaia DR3 as the Absolute Astrometric Reference} \label{subsec:gaia}

Gaia Data Release 3 (Gaia DR3) provides positions, parallaxes, and proper motions for approximately $1.8$ billion sources over the entire sky \citep{GaiaCollaboration2023}. Its reference frame, Gaia-CRF3, is the high-accuracy optical realization of the International Celestial Reference System (ICRS): it is defined by approximately $1.6$ million quasars and is aligned with the third realization of the International Celestial Reference Frame (ICRF3) \citep{Charlot2020} to within $\sim 0.02$~mas in global orientation \citep{GaiaCollaboration2023}.

We use Gaia DR3 exclusively as an astrometric reference catalog, retaining sources with fully determined five- or six-parameter solutions and using their positions, proper motions, uncertainties, $G$-band magnitudes, and standard quality indicators. These quantities are used to construct the reference-star samples and reject contaminated solutions, as described in Section~\ref{subsec:xmatch}.

\subsection{Cross-match and Reference-star Selection} \label{subsec:xmatch}

We cross-match CatWISE2020 with Gaia DR3 following the algorithm of \citet{Marrese2017, Marrese2019}, based on the Mahalanobis-distance formalism of \citet{Pineau2011}. The best counterpart is selected by a match score combining angular separation, position errors, and local source density. Because of its higher angular resolution, Gaia may contribute several sources to a single CatWISE2020 counterpart; these are retained as ``mates'' and recorded for each match.

After propagating Gaia positions to the CatWISE2020 epoch (J2015.4), the matching is performed in the ICRS. We adopt a $6.0$~arcsec search radius, a lower limit of $0.5$~arcsec on CatWISE position errors, and a confidence level of $K_\gamma = 5.256$. The match yields $835{,}564{,}225$ pairs ($46.12\%$ of Gaia DR3) corresponding to $712{,}121{,}039$ unique CatWISE2020 sources. The match rate rises from $\sim 7\%$ at high Galactic latitudes to $\sim 68\%$ near the plane, reflecting the different populations probed by the two surveys. The angular separations peak strongly at sub-arcsecond scales, and our adopted $1.5$~arcsec limit safely encloses all reliable counterparts. Table~\ref{tab:xm-summary} summarizes these statistics.

We construct two reference-star configurations (Table~\ref{tab:xm-thresholds}): the primary QSO+HQ configuration, combining Gaia-CRF3 quasars, Galactic-plane quasar candidates, and high-quality (HQ) stars, and a control HQ-only configuration without quasars. Both apply the same strict Gaia astrometric-quality cuts; each CatWISE source receives one classification per tile, with duplicate matches resolved by the highest score. Quasars come from Gaia-CRF3 and are identified spectroscopically, so the $W1-W2 \geq 0.4$ cut used to find quasars from CatWISE photometry alone \citep{Wu2024} is not applied. The quasar sample also includes the Galactic-plane quasar (GPQ) candidates of the GPQ catalog \citep{Fu2021,Fu2022,Huo2025}, tabulated by \citet{Ding2025}. Of 101,864 unique GPQ candidates, 97,974 enter the quasar sample, 2,859 have no qualifying counterpart, and the remaining 1,031 bright plane candidates without a Gaia-CRF3 entry are recorded in the HQ sample; both samples enter the fit with the same weights, so the solution is unaffected, and we count them with the quasars.

\begin{figure*}[htbp]
  \centering
  \begin{subfigure}{0.48\textwidth}
    \centering
    \caption{Quasars ($N = 1{,}322{,}134$)}
    \includegraphics[width=\linewidth]{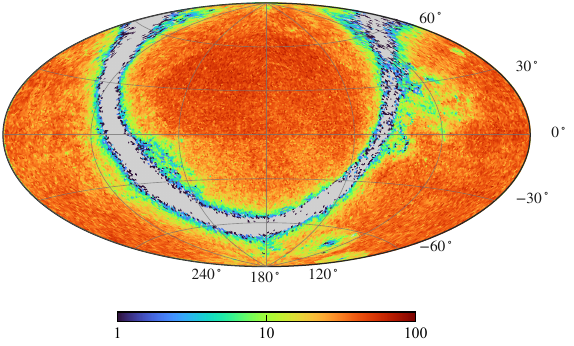}
    \label{fig:sky-qso}
  \end{subfigure}\hfill
  \begin{subfigure}{0.48\textwidth}
    \centering
    \caption{High-quality stars ($N = 349{,}318{,}120$)}
    \includegraphics[width=\linewidth]{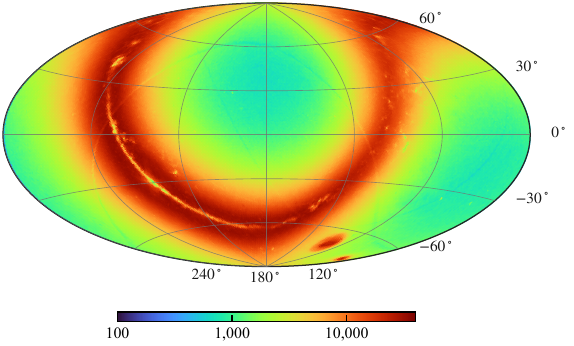}
    \label{fig:sky-hq}
  \end{subfigure}
  \caption{Sky distribution of the quasar (left) and high-quality-star (right) reference samples in an equatorial Aitoff projection. The quasar panel includes the GPQ candidates from \citet{Ding2025}; the high-quality-star panel remains dense along the Galactic Plane. The value in each HEALPix pixel ($N_{\rm side} = 64$) is shown on a logarithmic color scale. Gray regions contain no reference stars.}
  \label{fig:xm-sky}
\end{figure*}

As illustrated in Figure~\ref{fig:xm-sky}, which shows the source counts on a HEALPix grid (Hierarchical Equal Area isoLatitude Pixelization, $N_{\rm side}=64$; \citealt{Gorski2005}), the two samples exhibit highly complementary sky coverage: the quasar sample is sparser in the dust-obscured Galactic Plane, while the high-quality-star sample is dense there. Consequently, quasars provide uniform anchoring at high Galactic latitudes, while high-quality stars compensate for the obscuration along the plane, ensuring sufficient reference density across the sky.

\begin{table}[htbp]
  \centering
  \small
  \caption{Reference-star selection thresholds for the quasar and high-quality-star samples.}
  \label{tab:xm-thresholds}
  \begin{tabular}{lcc}
    \hline
    Quantity & Quasar sample & High-quality-star sample \\
    \hline
    Match score minimum & 0.3 & 0.5 \\
    Mates soft limit & 4 & 6 \\
    Score hard limit & 3.0 & 2.0 \\
    Angular separation & $< 1.5$~arcsec & $< 1.5$~arcsec \\
    \texttt{w1mpro\_pm} & --- & $< 16.5$~mag \\
    \texttt{w1snr\_pm} & --- & $> 5$ \\
    \texttt{astrometric\_params\_solved}\textsuperscript{(a)} & $31$ or $95$ & $31$ or $95$ \\
    RUWE\textsuperscript{(a)} & $< 1.4$ & $< 1.4$ \\
    \texttt{visibility\_periods\_used}\textsuperscript{(a)} & $\geq 8$ & $\geq 8$ \\
    \texttt{astrometric\_excess\_noise}\textsuperscript{(a)} & $< 2.0$ & $< 2.0$ \\
    \texttt{astrometric\_excess\_noise\_sig}\textsuperscript{(a)} & $< 5$ & $< 5$ \\
    \texttt{astrometric\_sigma5d\_max}\textsuperscript{(a)} & $< 15$ & $< 15$ \\
    \texttt{duplicated\_source}\textsuperscript{(a)} & 0 & 0 \\
    \texttt{non\_single\_star}\textsuperscript{(a)} & 0 & 0 \\
    \texttt{ipd\_frac\_multi\_peak}\textsuperscript{(a)} & 0 & 0 \\
    \texttt{ipd\_frac\_odd\_win}\textsuperscript{(a)} & 0 & 0 \\
    \hline
  \end{tabular}
  \begin{flushleft}
  \small $^{(a)}$ Standard Gaia DR3 astrometric and image-quality indicators \citep{GaiaCollaboration2023, Lindegren2021}. The QSO thresholds in this table apply to the Gaia-CRF3 quasar sample; GPQ candidates are added separately from the GPQ--Gaia match and are counted with the QSO sample (Section~\ref{subsec:xmatch}).
  \end{flushleft}
\end{table}

\begin{table}[htbp]
  \centering
  \small
  \caption{Summary of the CatWISE2020--Gaia DR3 cross-match and reference-star samples. Counts are one-to-one in the CatWISE2020 direction.}
  \label{tab:xm-summary}
  \begin{tabular}{lc}
    \hline
    Quantity & Value \\
    \hline
    CatWISE2020 sources & $1{,}890{,}715{,}640$ \\
    Gaia DR3 sources & $1{,}811{,}709{,}771$ \\
    Cross-matched pairs & $835{,}564{,}225$ ($46.12\%$ of Gaia; $44.19\%$ of CatWISE) \\
    Unique matched CatWISE2020 sources & $712{,}121{,}039$ ($37.66\%$ of CatWISE) \\
    Gaia-CRF3 sources & $1{,}614{,}173$ \\
    Gaia-CRF3 recovered in match & $1{,}602{,}196$ ($99.26\%$) \\
    QSO reference stars & $1{,}322{,}143$ ($1{,}322{,}134$ unique) \\
    HQ reference stars & $349{,}318{,}120$ ($41.81\%$ of matched pairs) \\
    Total reference entries & $350{,}640{,}263$ \\
    \hline
  \end{tabular}
  \begin{flushleft}
  \small The QSO and HQ samples are disjoint after per-tile de-duplication. The QSO sample contains $1{,}223{,}129$ Gaia-CRF3 quasars ($76.34\%$ of the $1{,}602{,}196$ recovered in the match) and $99{,}005$ GPQ candidates, of which $97{,}974$ enter the QSO sample and $1{,}031$ are recorded in the HQ sample but counted with the quasars (Section~\ref{subsec:xmatch}).
  \end{flushleft}
\end{table}

\subsection{Validation Samples} \label{subsec:validation-samples}

Instead of defining a held-out sample prior to the fit, we validate the solution with sources that either do not enter a given configuration or are excluded from all of them. The iterative $3\sigma$ clipping in the fit serves only to purify the reference stars; cross-matched sources rejected by the clipping are corrected with the final solution in the same way as sources without a counterpart.

We use the two reference configurations of Section~\ref{subsec:xmatch}: the QSO+HQ configuration, which defines the released catalog, and the HQ-only configuration, which excludes quasars at every stage and fits $349{,}317{,}049$ HQ references over the same $18{,}240$ tiles. We also run a QSO-only test, which uses quasar references alone and probes the quasar-sparse regime in which $1{,}651$ tiles contain no quasar reference.

Two validation sets follow from these runs. Of the $1{,}602{,}196$ Gaia-CRF3 quasars recovered in the match, $1{,}602{,}135$ have a unique CatWISE counterpart after per-tile de-duplication; spread over $16{,}640$ tiles, they never constrain the HQ-only solution, so their post-calibration residuals there give an independent test of the absolute frame alignment. The second set comprises the $388{,}447{,}157$ matched sources that are not reference stars; these matches fail the quasar and HQ quality cuts, so they probe the correction on a population for which it was not tuned rather than providing an independent accuracy validation. For the spatial comparison we retain the $5{,}000$ highest-score matches per tile ($66{,}843{,}063$ sources). Section~\ref{sec:validation} presents these tests, and Figure~\ref{fig:validation-sky} compares the three solutions over the sky.

\section{Sliding Least-Squares Plate-Constant Recalibration} \label{sec:method}

This section describes the sliding least-squares plate-constant model used to recalibrate the CatWISE2020 positions onto Gaia DR3. Applied independently to each tile without prior correction, the method fits a local plate-constant model on a grid, predicts positions by bilinear interpolation between the surrounding grid models, and applies a final local correction from nearby references.

\subsection{Tile Coordinates, Epoch, and Tangent-Plane Projection} \label{subsec:coordinates}

Each CatWISE2020 tile corresponds to a $2048\times2048$ pixel full-depth coadded image with a pixel scale of $2.75$~arcsec. The pixel coordinates \texttt{wx} and \texttt{wy} are defined with the origin at the tile corner. For the plate-constant fit, we normalize these coordinates to $[-1,1]$ as $\tilde{x} = (wx - x_c)/s$ and $\tilde{y} = (wy - y_c)/s$, with $x_c = y_c = 1024$ the tile center and $s = 1024$ the half-size of the tile.

We propagate the Gaia DR3 positions from J2016.0 to the CatWISE2020 epoch J2015.4 ($\Delta t = -0.6$~yr) using linear proper-motion relations; parallax and radial-velocity terms are negligible over this interval. Both the propagated Gaia positions and the CatWISE2020 coordinates are then projected onto a common tangent plane centered on the tile center $(\alpha_0, \delta_0)$ using the standard gnomonic projection:
\begin{equation}
\xi = \frac{\cos\delta \sin(\alpha - \alpha_0)}{\sin\delta_0 \sin\delta + \cos\delta_0 \cos\delta \cos(\alpha - \alpha_0)},
\qquad
\eta = \frac{\cos\delta_0 \sin\delta - \sin\delta_0 \cos\delta \cos(\alpha - \alpha_0)}{\sin\delta_0 \sin\delta + \cos\delta_0 \cos\delta \cos(\alpha - \alpha_0)}.
\label{eq:projection}
\end{equation}
Applying the same projection to both catalogs ensures that the plate-constant model operates directly on tangent-plane differences; the inverse transformation converts the final predicted coordinates back to equatorial coordinates.

\subsection{Local Plate-Constant Model and Robust Weighted Fit} \label{subsec:model}

\begin{figure}[htbp]
  \centering
  \includegraphics[width=0.5\textwidth]{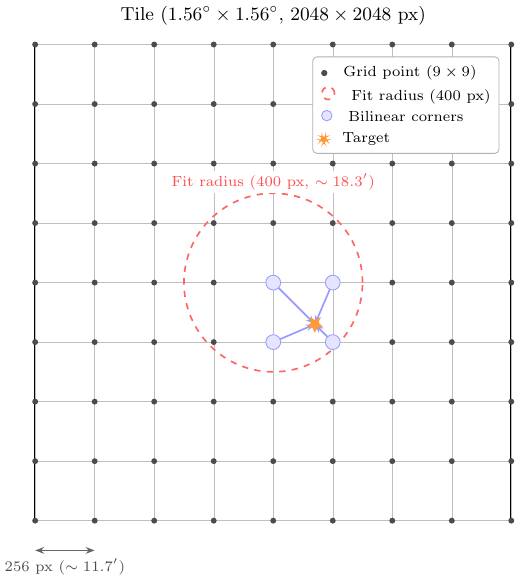}
  \caption{Schematic illustration of the sliding grid and bilinear interpolation. The dashed circle shows the fit radius at one grid point, and the arrows indicate how the four surrounding grid models (blue circles) are combined to predict the position of a target source (orange star).}
  \label{fig:sliding-grid}
\end{figure}

\paragraph{Sliding grid.}
To capture small-scale systematics, we use a sliding-window approach rather than a single global polynomial across the tile. The plate-constant model is defined on a regular $9\times9$ grid with a spacing of $256$~pixels (an angular step of $\sim 11.7$~arcmin). At each grid point, all reference stars within a circular radius of $400$~pixels ($\sim 18.3$~arcmin) are collected and fitted independently. The final prediction, described below, uses a slightly smaller radius of $350$~pixels to suppress more distant stars. The layout and interpolation scheme are illustrated in Figure~\ref{fig:sliding-grid}.

\paragraph{Local plate-constant model.}
At each grid point, the tangent-plane positions are modeled with polynomial basis functions, along with explicit magnitude and color terms. Magnitude and color are normalized per tile as $M = (W_1 - \overline{W_1})/\sigma_{W_1}$ and $C = [(W_1 - W_2) - \overline{W_1 - W_2}]/\sigma_{W_1 - W_2}$. The full third-order model is solved independently for the two components:
\begin{align}
\xi_{\rm pred} &= a_0 + a_1\tilde{x} + a_2\tilde{y} + a_3\tilde{x}^2 + a_4\tilde{x}\tilde{y} + a_5\tilde{y}^2 + a_6\tilde{x}^3 + a_7\tilde{x}^2\tilde{y} + a_8\tilde{x}\tilde{y}^2 + a_9\tilde{y}^3 + k_{\rm mag,\xi}M + k_{\rm cl,\xi}C,
\label{eq:xi-basis} \\[6pt]
\eta_{\rm pred} &= b_0 + b_1\tilde{x} + b_2\tilde{y} + b_3\tilde{x}^2 + b_4\tilde{x}\tilde{y} + b_5\tilde{y}^2 + b_6\tilde{x}^3 + b_7\tilde{x}^2\tilde{y} + b_8\tilde{x}\tilde{y}^2 + b_9\tilde{y}^3 + k_{\rm mag,\eta}M + k_{\rm cl,\eta}C,
\label{eq:eta-basis}
\end{align}
where lower orders drop the higher-degree terms but retain magnitude and color terms. The model order is chosen dynamically according to the number of available reference stars: order 3 (24 coefficients for $\xi$ and $\eta$) for $N_{\rm ref} \geq 150$; order 2 (16 coefficients) for $30 \leq N_{\rm ref} < 150$; and order 1 (10 coefficients) for $8 \leq N_{\rm ref} < 30$. Grid points with fewer than $8$ references are not fitted and carry no model; a target for which fewer than four surrounding grid models are available is predicted from the nearest fitted grid point, so no source is left without a correction.

\paragraph{Regularization and weighting.}
To stabilize fits in regions with uneven reference-star distributions, we apply a Tikhonov (ridge) regularization \citep{Tikhonov1977}, with strengths $\lambda = 10^{-8}$ for linear terms, $10^{-4}$ for higher-order polynomial terms, and $10^{-2}$ for magnitude and color terms. Each reference star is assigned a fit weight $w_{\rm fit} = w_{\rm pos} (\frac{1}{2} w_{\rm score} + \frac{1}{2} w_{\rm mates})$, where the position weight is $w_{\rm pos} = 1/(\sigma_\xi^2 + \sigma_\eta^2)$, and the match-quality weights are $w_{\rm score} = \mathrm{clip}(\mathrm{score}/3.0,\, 0.1,\, 1.0)$ and $w_{\rm mates} = 1/[1 + 0.1\,\max(N_{\rm mates} - 1,\, 0)]$. The quantities $\mathrm{score}$ and $N_{\rm mates}$ are the match-quality parameters of the cross-match procedure of \citet{Marrese2017, Marrese2019}: the score measures the reliability of the association, and $N_{\rm mates}$ is the number of Gaia counterparts sharing one CatWISE source. The constants ($3.0$, $0.1$, and $0.1$) are empirical: they give unit weight to secure single matches, floor the weight of the weakest matches at $0.1$, and reduce the weight smoothly with increasing multiplicity. We combine them additively because they encode independent information: match reliability and angular-resolution mismatch. A multiplicative combination would over-penalize low-score, high-mate sources, which are common in crowded regions yet not necessarily unreliable.

\paragraph{Robust iterative fitting.}
The fit is performed iteratively (up to 20 times per grid point). The robust scatter of the residuals is estimated from the median absolute deviation, $\mathrm{MAD} = \operatorname{median}(|r_i - \operatorname{median}(r)|)$. For a Gaussian distribution $\mathrm{MAD} = 0.6745\,\sigma$, so the factor $1.4826 = 1/0.6745$ converts it into a consistent, outlier-resistant estimator of the standard deviation $\sigma_{\rm MAD}$ \citep{Hampel1974, Beers1990, Rousseeuw1993}; stars exceeding $3\sigma_{\rm MAD}$ in either coordinate are removed, and the fit is repeated. The formal covariance matrix $(\mathbf{A}^T \mathbf{W} \mathbf{A})^{-1}$ is recorded only as an internal diagnostic; the true accuracy is assessed through external consistency checks (Section~\ref{sec:validation}).

\subsection{Bilinear Interpolation and Fine Correction} \label{subsec:interp}

For a target source at (\texttt{wx}, \texttt{wy}), predicted tangent-plane coordinates are computed by two-dimensional bilinear interpolation of the four surrounding grid models:
\begin{equation}
\begin{pmatrix}
\xi_{\rm pred}(\texttt{wx}, \texttt{wy}) \\[2pt] \eta_{\rm pred}(\texttt{wx}, \texttt{wy})
\end{pmatrix}
= \frac{1}{\sum_k w_k^{\rm geo}\, q_k} \sum_k w_k^{\rm geo}\, q_k
\begin{pmatrix}
\xi_k \\[2pt] \eta_k
\end{pmatrix},
\label{eq:bilinear}
\end{equation}
where the sum runs over the four grid points surrounding the target, $(\xi_k,\eta_k)$ are the tangent-plane coordinates predicted by grid model $k$, and $w_k^{\rm geo} = (1-|\delta x_k|/\Delta_g)(1-|\delta y_k|/\Delta_g)$ are the standard bilinear weights, with $\delta x_k$ and $\delta y_k$ the offsets from the target to grid point $k$, and $\Delta_g = 256$ pixels the grid spacing. The weights depend only on the target position in the $(x,y)$ plane. The factor $q_k = \min(1, \max(0.1, N_k/100))$ down-weights sparse grid points. Models deviating from the median prediction by $>200$~mas are discarded unless fewer than two remain.

After bilinear prediction, a fine correction is applied using all reference stars within a $350$-pixel radius through a KD-tree:
\begin{equation}
\Delta \xi = \frac{\sum_j w_j^{\rm fine}\, \delta\xi_j}{\sum_j w_j^{\rm fine}}, \qquad \Delta \eta = \frac{\sum_j w_j^{\rm fine}\, \delta\eta_j}{\sum_j w_j^{\rm fine}},
\label{eq:fine}
\end{equation}
with $w_j^{\rm fine} = \exp[-d_j^2 / (2\sigma_w^2)]$ and $\sigma_w = 175$~pixels. This Gaussian scale corresponds to a $2\sigma_w$ truncation at the $350$-pixel search radius, ensuring the correction is driven by local stars. If fewer than three references are found, the fine correction is zero. The final position is computed by applying $\Delta\xi$ and $\Delta\eta$ and converting back to equatorial coordinates.

\subsection{Tile-level Quality Control and Failure Criteria} \label{subsec:qc}

For each tile, we assess the calibration quality by comparing the two-dimensional positional bias of reference stars before and after the fit. We use $b_{\rm med} = (\tilde{\Delta\alpha}^2 + \tilde{\Delta\delta}^2)^{1/2}$ and $b_{\rm mean} = (\langle\Delta\alpha\rangle^2 + \langle\Delta\delta\rangle^2)^{1/2}$, where $\Delta\alpha = (\alpha - \alpha_{\rm Gaia})\cos\delta_{\rm Gaia}$ and $\Delta\delta = \delta - \delta_{\rm Gaia}$, and $\tilde{\Delta\alpha}$ and $\langle\Delta\alpha\rangle$ denote the median and mean residuals, respectively. A tile is flagged as \texttt{degraded} if either $b_{\rm med}$ increases after correction or $b_{\rm mean}$ increases by more than a factor of three. This yields $73$ degraded tiles ($0.40\%$) in the QSO+HQ configuration. All tiles are still corrected to maintain a uniform all-sky anchor to Gaia DR3, but the flag is included in the public table to warn of less reliable corrections.

\section{Recalibration Results} \label{sec:results}

This section presents the results of the recalibration applied to all $18{,}240$ CatWISE2020 tiles. We assess the pre- and post-calibration positional residuals, and the dependence on magnitude, color, and source density. Unless otherwise stated, all results refer to the QSO+HQ configuration; the HQ-only configuration is discussed in Section~\ref{sec:validation}.

\subsection{Systematics and the Effective Correction Field} \label{subsec:systematics}

The positional residual between CatWISE2020 and the propagated Gaia DR3 positions is defined as:
\begin{equation}
\Delta\alpha_{\rm pre} = (\alpha_{\rm CatWISE} - \alpha_{\rm Gaia})\cos\delta_{\rm Gaia}, \qquad \Delta\delta_{\rm pre} = \delta_{\rm CatWISE} - \delta_{\rm Gaia},
\label{eq:pre-residual}
\end{equation}
where both components are in milliarcseconds.

Over the $18{,}240$ tiles, the distributions of per-tile median and mean biases ($b_{\rm med}$ and $b_{\rm mean}$; Section~\ref{subsec:qc}) have global medians of $50.08$~mas and $48.21$~mas. At the source level, the pre-calibration signed medians are $(-5.95, +15.65)$~mas, with tails extending to hundreds of milliarcseconds. This non-zero offset reflects the reference-frame difference between CatWISE2020 and Gaia DR3 and is present across the entire sky. The tile-averaged offsets we recover broadly agree with the corrections of \citet{Marocco2021} (with opposite signs, since they tabulate $\text{Gaia} - \text{CatWISE}$).

\begin{figure*}[htbp]
    \centering
    (a) Galactic center: \texttt{2735m319}\\[2pt]
    \includegraphics[width=\textwidth]{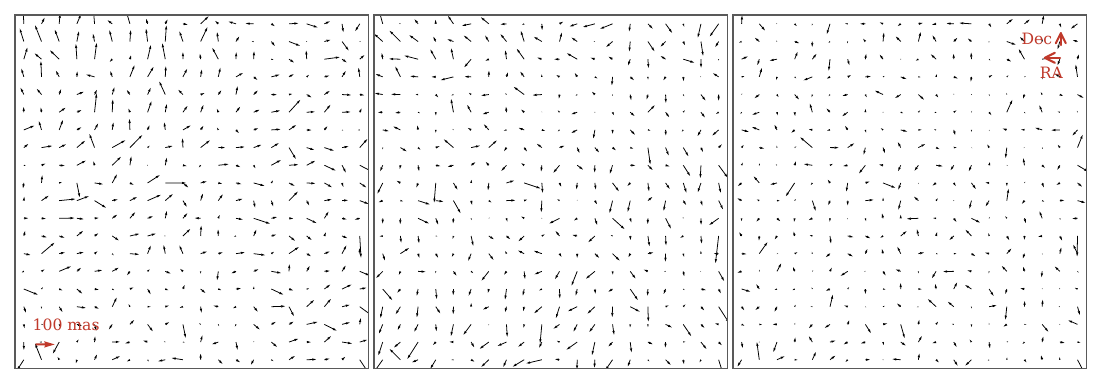}\\[6pt]
    (b) High Galactic latitude: \texttt{2314p000}\\[2pt]
    \includegraphics[width=\textwidth]{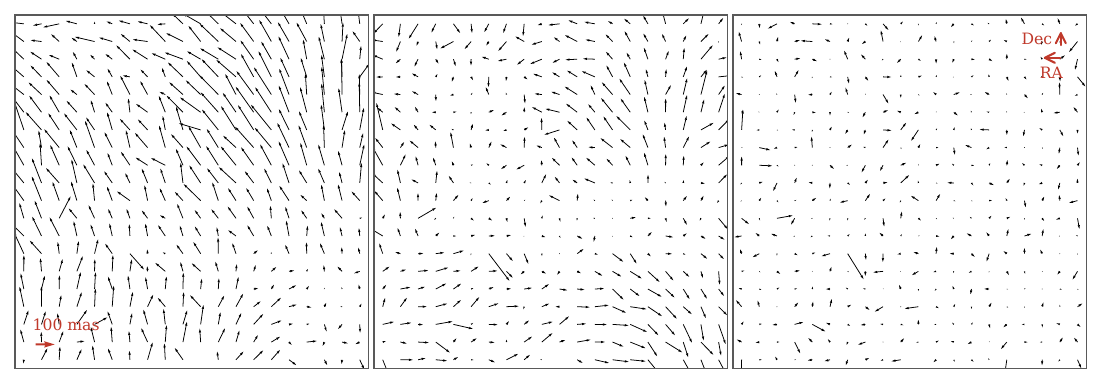}

    \caption{Residual vector fields for two representative tiles: the Galactic-center field (\texttt{2735m319}, top row), and a high-latitude field (\texttt{2314p000}, bottom row). Panels from left to right: original residuals, constant tile-level offsets from \citet{Marocco2021}, and the sliding $9\times9$ grid correction presented in this work. Arrows show the median residual in each $20\times20$ bin; the red bar in the left panel indicates $100$~mas, and the red arrows indicate the directions of increasing right ascension and declination.}
    \label{fig:vector-fields}
\end{figure*}

To correct these systematics, our model applies an effective spatial transformation to the catalog, defined as the difference between the recalibrated and the original positions. The correction field has a median amplitude consistent with the pre-calibration residuals, and it varies smoothly across each tile rather than acting as a single bulk translation. The difference between a constant tile-level shift and the sliding model is illustrated in Figure~\ref{fig:vector-fields}, where we show the Galactic-center field (\texttt{2735m319}) and a high-latitude field (\texttt{2314p000})\footnote{Tile identifiers encode the tile center: the four digits before the letter give the right ascension in units of $0.1^\circ$ (e.g.\ $2735$ is $273.5^\circ$), the letter \texttt{p} or \texttt{m} the sign of the declination, and the three following digits the declination in units of $0.1^\circ$ (e.g.\ $319$ is $31.9^\circ$); thus \texttt{2735m319} is centered at $(\alpha,\delta)=(273.5^\circ,-31.9^\circ)$ \citep{Marocco2021}.}; both have sufficient reference stars for a stable fit and are not flagged as degraded. The published constant offsets reduce the global bias but leave local gradients, whereas the $9\times9$ grid correction removes most of them.

\subsection{Post-calibration Residuals} \label{subsec:post-residuals}

\begin{figure}[htbp]
  \centering
  \includegraphics[width=0.45\textwidth]{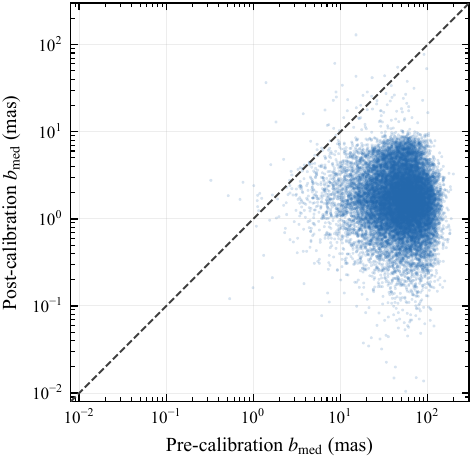}
  \caption{Pre- versus post-calibration per-tile median bias on a logarithmic scale. Each point represents one CatWISE2020 tile. The dashed line is $y=x$.}
  \label{fig:pre-post-bias}
\end{figure}

\begin{figure*}[htbp]
  \centering
  \includegraphics[width=\textwidth]{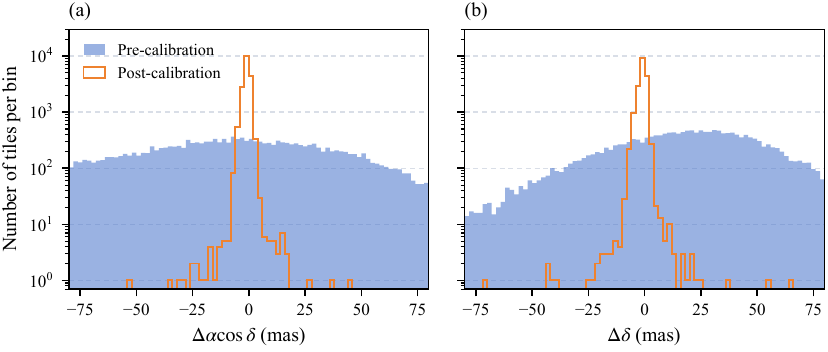}
  \caption{Distributions of the per-tile median residuals $\Delta\alpha\cos\delta$ (a) and $\Delta\delta$ (b) before (filled blue) and after (orange outline) recalibration. The vertical axis is logarithmic.}
  \label{fig:resid-hist}
\end{figure*}

The post-calibration residual ($\Delta\alpha_{\rm post}$, $\Delta\delta_{\rm post}$) is obtained by replacing the original CatWISE positions in Equation~\ref{eq:pre-residual} with the predicted positions. Although these residuals remain dominated by the intrinsic random error of CatWISE2020, their systematic component is substantially reduced. Figure~\ref{fig:pre-post-bias} shows the per-tile median biases, with the vast majority of the $18{,}240$ tiles falling well below the $y=x$ diagonal. The per-tile median residuals (Figure~\ref{fig:resid-hist}a,b) narrow from medians of $(-5.89, +20.81)$~mas to $(-0.78, -0.81)$~mas. At the source level, the median residuals decrease from $(-5.95, +15.65)$~mas to $(-1.35, -1.75)$~mas, the mean residuals decrease from $(-7.77, +10.81)$~mas to $(-0.92, -3.82)$~mas, and $73$ tiles ($0.40\%$) are flagged as degraded.

To quantify this reduction, we define the per-tile fractional improvement as:
\begin{equation}
f_{\rm imp} = 1 - \frac{b_{\rm med}^{\rm post}}{b_{\rm med}^{\rm pre}}.
\label{eq:improvement}
\end{equation}
The median improvement across all tiles is $96.48\%$, and $98.91\%$ of the tiles improve by more than $50\%$.

\begin{figure*}[htbp]
  \centering
  \hspace*{0.0576\textwidth}%
  \makebox[0.4190\textwidth][c]{Pre-calibration}%
  \hspace*{0.0380\textwidth}%
  \makebox[0.4190\textwidth][c]{Post-calibration}\\[1pt]
  (a) Per-tile median bias\\[1pt]
  \hspace*{0.05\textwidth}%
  \includegraphics[width=0.95\textwidth]{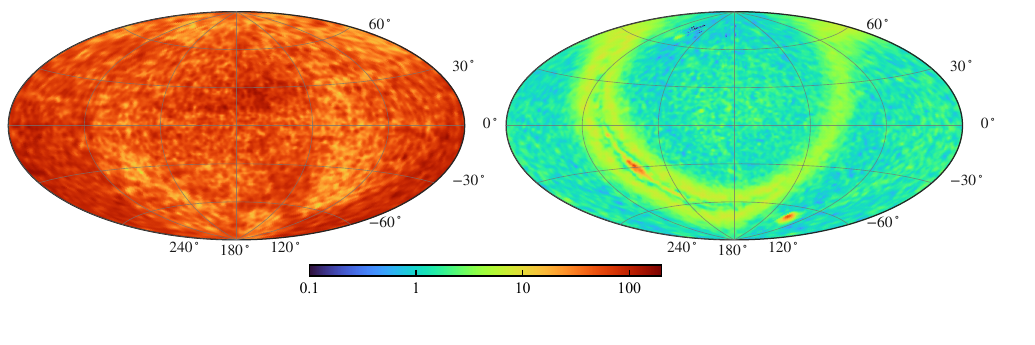}\\[4pt]
  (b) Per-tile median residual components\\[2pt]
  \begin{minipage}[c]{0.05\textwidth}\centering\rotatebox{90}{$\Delta\alpha\cos\delta$}\end{minipage}\hfill
  \begin{minipage}[c]{0.95\textwidth}\centering\includegraphics[width=\linewidth]{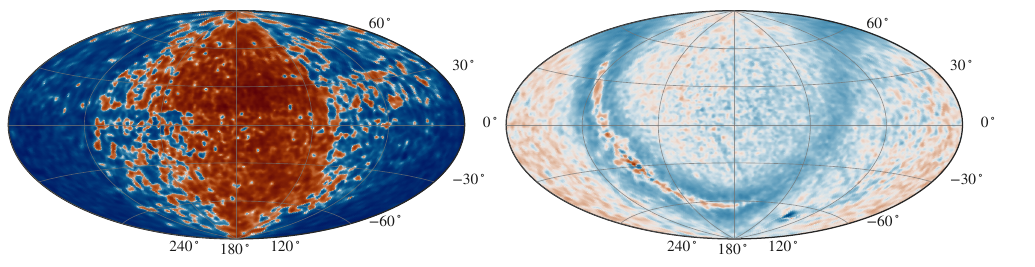}\end{minipage}\\[2pt]
  \begin{minipage}[c]{0.05\textwidth}\centering\rotatebox{90}{$\Delta\delta$}\end{minipage}\hfill
  \begin{minipage}[c]{0.95\textwidth}\centering\includegraphics[width=\linewidth]{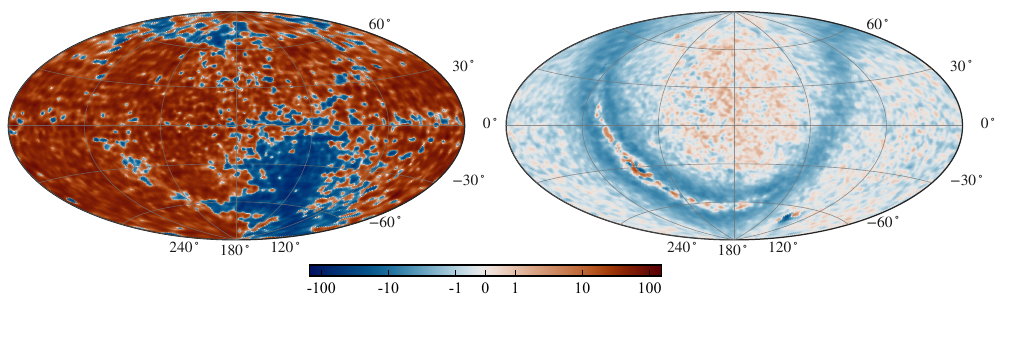}\end{minipage}
  \caption{Per-tile median bias $b_{\rm med}$ (a) and its components $\Delta\alpha\cos\delta$ and $\Delta\delta$ (b) in equatorial Aitoff projection with medians computed from the reference stars in the fit. Left and right halves give the pre- and post-calibration values on a logarithmic scale for $b_{\rm med}$ and a symmetric-logarithmic scale for the signed components. Maps are smoothed with a Gaussian of full width at half maximum (FWHM) $2.0^\circ$ on an $N_{\rm side}=64$ grid.}
  \label{fig:sky-residual-maps}
\end{figure*}

Figure~\ref{fig:sky-residual-maps} shows the per-tile median bias and its two components over the sky, before (left) and after (right) recalibration. These maps show the residuals of the reference stars used in the fit; the independent tests are presented in Section~\ref{sec:validation}. The post-calibration reference-star maps show that the sky-wide gradients present initially are largely removed, with the remaining local structure confined to crowded fields such as the Galactic Plane and the Magellanic Clouds. The QSO validation shows a residual global dipole of $10$--$20$~mas in the QSO+HQ solution and a larger $\sim40$~mas dipole in the independent HQ-only solution; the former is below the $35$~mas single-source floor, the latter close to it, and the local residuals are $15$--$24$~mas. The global orientation is quantified by the VSH decomposition in Section~\ref{subsec:frame-orientation}.

\subsection{Dependence on Magnitude, Color, and Source Density} \label{subsec:dependence}

\begin{figure*}[htbp]
  \centering
  \hspace*{0.085\textwidth}%
  \makebox[0.4265\textwidth][c]{Pre-calibration}%
  \hspace*{0.047\textwidth}%
  \makebox[0.4265\textwidth][c]{Post-calibration}\\[2pt]
  \includegraphics[width=\textwidth]{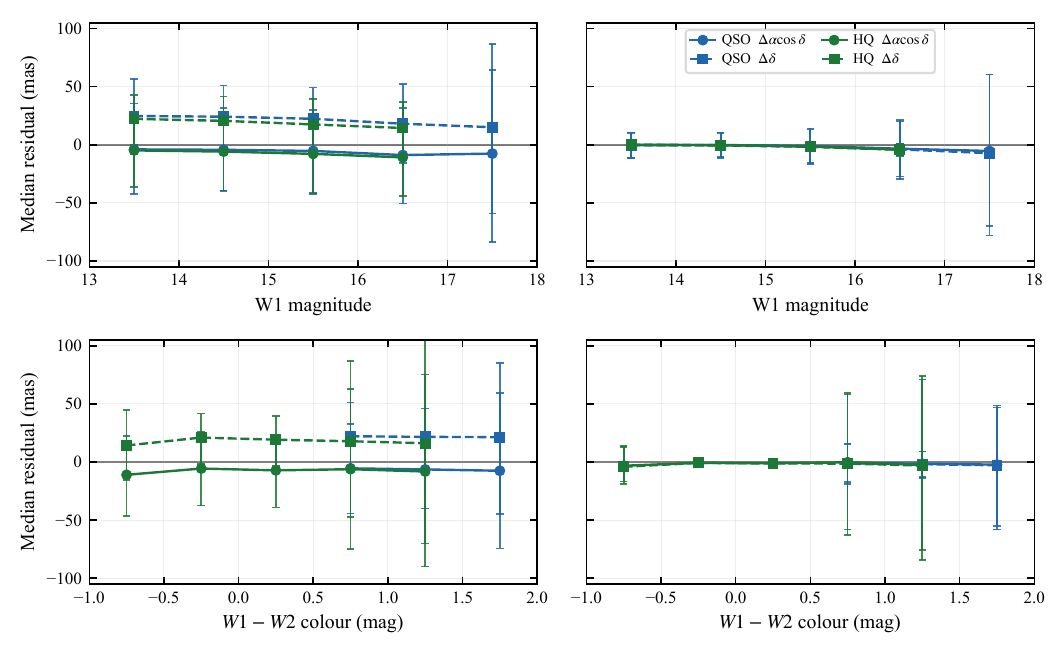}
  \caption{Per-tile median residual as a function of W1 magnitude (top row) and $W1-W2$ color (bottom row), before (left column) and after (right column) recalibration. Circles and solid lines show $\Delta\alpha\cos\delta$; squares and dashed lines show $\Delta\delta$. Error bars indicate the 25th--75th percentile range of the per-tile medians. The legend applies to all four panels.}
  \label{fig:magnitude-color-dependence}
\end{figure*}

Figure~\ref{fig:magnitude-color-dependence} presents the median residual versus W1 magnitude and $W1-W2$ color. While the pre-calibration residuals exhibit systematic offsets that grow for fainter sources, the post-calibration residuals are largely flattened over the intermediate magnitude range. At the faint end, the residuals increase, especially at low Galactic latitudes, where crowding dominates; the larger error bars reflect the random degradation of CatWISE2020 astrometry \citep{Marocco2021}. For the main color range, no significant color dependence remains, confirming that the explicit color term absorbs these systematics. Quasars show slightly smaller residuals than stars at matched magnitude.

The calibration is most effective in fields with sufficient quasar content. The median $b_{\rm med}^{\rm post}$ decreases from $4.11$~mas in tiles with no quasars to $1.34$~mas in tiles with $>100$ quasars, confirming that quasars are crucial for absolute anchoring. In the $1{,}651$ tiles ($9.05\%$) lacking quasar references, most of them crowded low-latitude fields, the model still removes the bulk of the systematics, although crowding leaves biases of a few milliarcseconds. The released table provides these local counts to assess correction reliability.

\section{Consistency Validation and Reference-frame Assessment} \label{sec:validation}
\subsection{Validation with Non-reference Sources and Quasars} \label{subsec:validation}

To test the generalization of the recalibration, we use the two validation sets defined in Section~\ref{subsec:validation-samples}: the $388{,}447{,}157$ non-reference matches and the $1{,}602{,}135$ Gaia-CRF3 quasars that do not enter the HQ-only solution. As noted there, the non-reference set is a stress test on the rejected population rather than an independent validation of reference-quality sources. Its residuals are slightly offset from those of the reference stars (medians $-1.4$ and $-1.8$~mas): the non-reference medians are $-3.4$ and $-0.2$~mas and the means $-4.90$ and $-1.10$~mas, confirming that the calibration generalizes beyond the strictly filtered reference set.

For the Gaia-CRF3 quasars, the HQ-only and QSO+HQ configurations yield median residuals of $(-2.41, -1.91)$~mas and $(-1.56, -1.19)$~mas in (RA, Dec), and means of $(-1.43, -0.91)$~mas and $(-0.94, -0.52)$~mas. The two configurations agree to within $0.85$~mas in RA and $0.72$~mas in Dec, well below the $35$~mas single-source floor and demonstrating a stable absolute frame alignment. A global difference between quasar- and star-anchored frames has also been reported for CatWISE2020 by \citet{Wang2025}.

\begin{figure*}[htbp]
  \centering
  (a) QSO+HQ: non-reference matches\\[1pt]
  \includegraphics[width=0.74\textwidth]{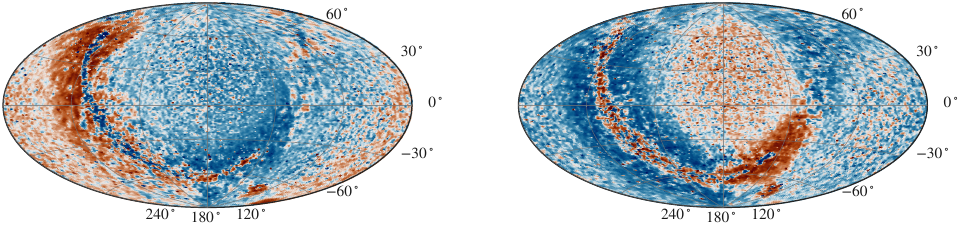}\\[4pt]
  (b) QSO-only: non-reference stars\\[1pt]
  \includegraphics[width=0.74\textwidth]{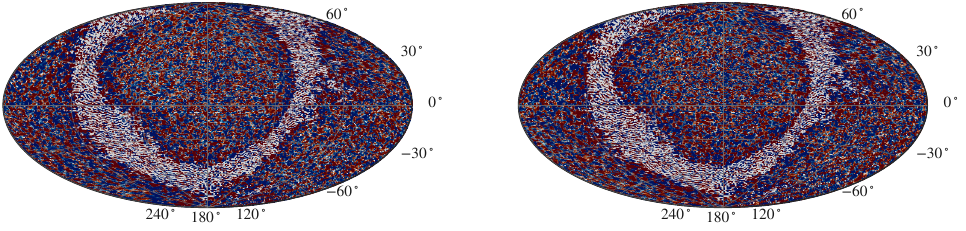}\\[4pt]
  (c) HQ-only + QSO zero-point: quasars\\[1pt]
  \includegraphics[width=0.74\textwidth]{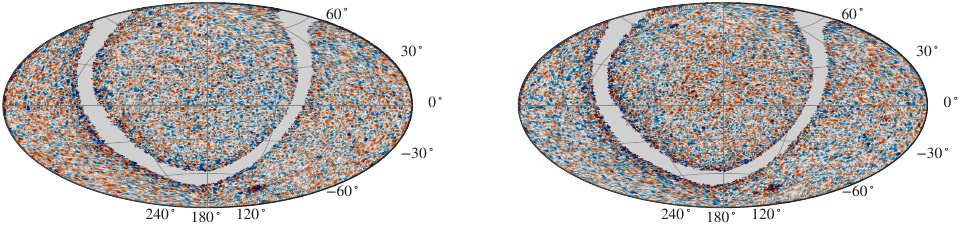}\\[4pt]
  (d) QSO+HQ: quasars\\[1pt]
  \includegraphics[width=0.74\textwidth]{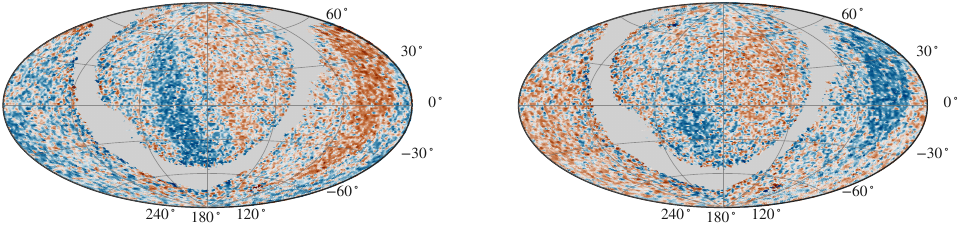}\\[4pt]
  (e) HQ-only: quasars\\[1pt]
  \includegraphics[width=0.74\textwidth]{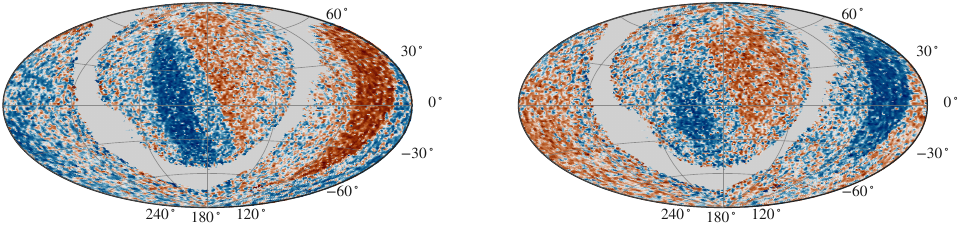}\\[2pt]
  \includegraphics[width=0.34\textwidth]{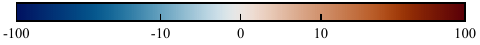}
  \caption{Post-calibration residual maps in equatorial Aitoff projection. Panel (a) is restricted to the $5{,}000$ highest-score matches per tile ($66{,}843{,}063$ sources); panel (d) shows the quasars of the QSO+HQ solution and panel (e) those of the HQ-only solution, which provides the independent test. Panels (a), (b), (d), and (e) show per-tile medians smoothed with a Gaussian of FWHM $1.0^\circ$ on an $N_{\rm side}=64$ grid; panel (c) is smoothed at the same scale from the individual QSOs, after removal of the per-tile QSO median.}
  \label{fig:validation-sky}
\end{figure*}

Figure~\ref{fig:validation-sky} provides spatial corroboration. Restricting the non-reference panel to the 5{,}000 highest-score matches per tile smooths the map but leaves the fitted global dipoles unchanged, so the coherent pattern is not produced by a few extreme sources. The QSO+HQ solution reduces the 1st--99th percentile range of the smoothed quasar residuals from roughly $\pm65$~mas to $\pm40$~mas and the large-scale term to about $17$~mas in each coordinate, below the $35$~mas floor, with local residuals of $15$--$24$~mas. The QSO-only configuration remains a stress test, since $1{,}651$ tiles have no quasar reference (panel b). The remaining pattern, including the spoke-like structure visible in the maps, is consistent with residual scan- and epoch-dependent systematics, which we discuss in Section~\ref{sec:discussion}.

\subsection{Global Orientation and Regional Performance} \label{subsec:frame-orientation}

The orientation of the recalibrated frame relative to Gaia-CRF3 is assessed by decomposing the post-calibration residual vector field into vector spherical harmonics (VSH), following \citet{Mignard2012}:
\begin{equation}
\vec{V}(\alpha,\delta)=\sum_{\ell=1}^{\ell_{\rm max}}\sum_{m=-\ell}^{\ell}\left[ t_{\ell m}\vec{T}_{\ell m}(\alpha,\delta)+s_{\ell m}\vec{S}_{\ell m}(\alpha,\delta)\right],
\label{eq:vsh}
\end{equation}
where $\vec{T}_{\ell m}$ and $\vec{S}_{\ell m}$ are the toroidal and spheroidal harmonics, and $t_{\ell m}$ and $s_{\ell m}$ are the coefficients up to $\ell_{\rm max} = 2$. The $\ell = 1$ terms represent a global rotation and glide, and the quadrupole is retained so that it does not bias the dipole; only the $\ell = 1$ terms are discussed below.

\begin{figure*}[htbp]
  \centering
  \includegraphics[width=0.98\textwidth]{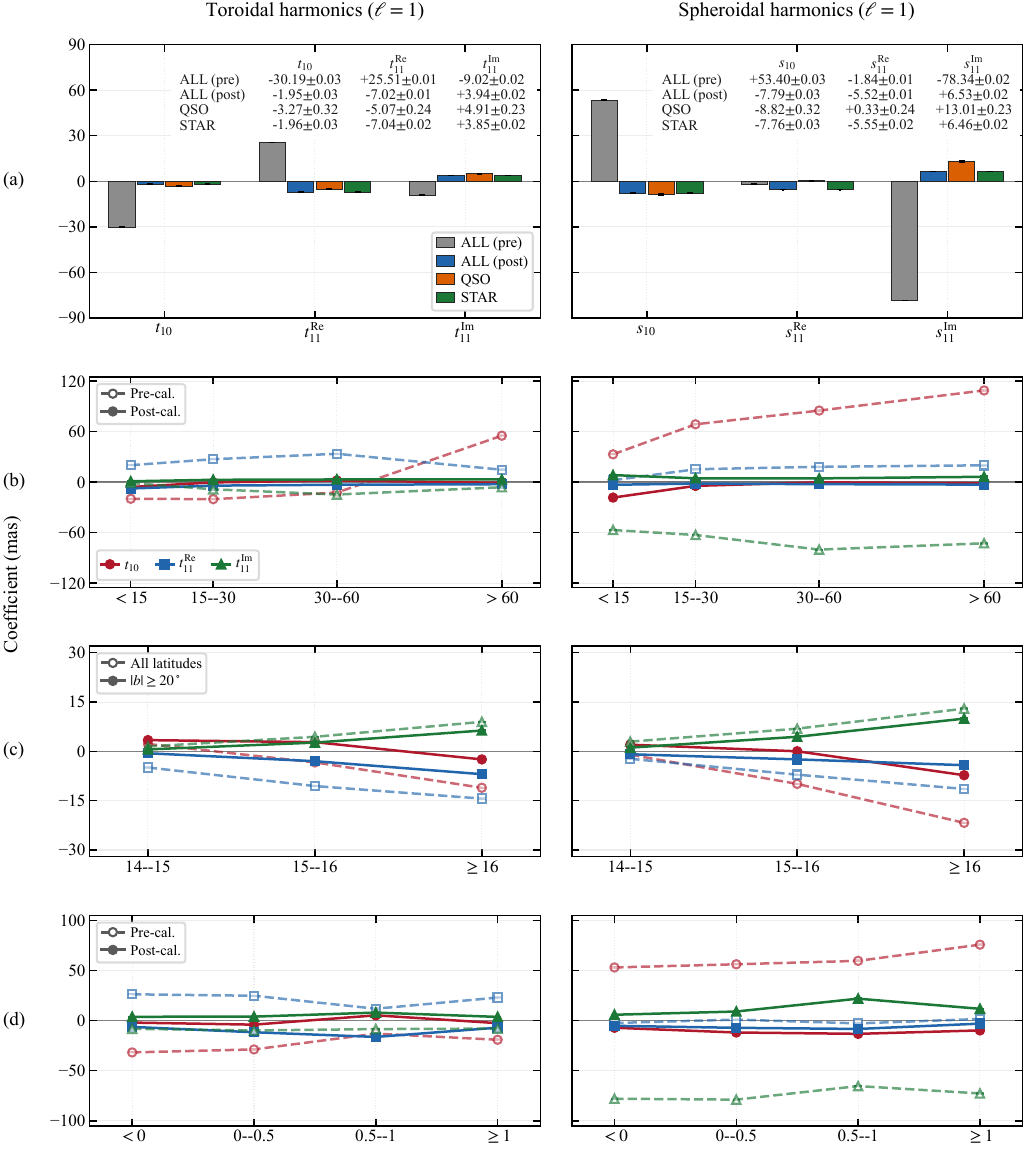}
  \caption{First-order ($\ell=1$) VSH coefficients. The left and right columns show the toroidal and spheroidal harmonics. (a) Full-sky fits for the complete sample before and after recalibration, and for the quasar-only and star-only subsets; (b) Galactic-latitude bins; (c) W1-magnitude bins after recalibration, comparing the all-latitude fit (open symbols, dashed lines) with the fit restricted to $|b|\geq20^\circ$ (filled symbols, solid lines); (d) $W1-W2$ color bins. In panels (b) and (d), open symbols with dashed lines show pre-calibration values and filled symbols with solid lines show post-calibration values. The insets list the coefficient values with their $1\sigma$ formal errors.}
  \label{fig:vsh-coefficients}
\end{figure*}

Figure~\ref{fig:vsh-coefficients}(a) shows the full-sky $\ell=1$ coefficients for the four subsets. The quasar-only and star-only solutions agree in the toroidal dipole to within $2$~mas and differ in the spheroidal dipole by up to $\sim6.5$~mas, a difference consistent with their different sky distributions and with the quasar-star differences reported by \citet{Wang2025}, and small compared with the $35$~mas single-source floor. Panels (b)--(d) show the dependence on Galactic latitude, W1 magnitude, and $W1-W2$ color. Even at $|b|<15^\circ$, the post-calibration coefficients remain well constrained, most terms being reduced to within a few to ten milliarcseconds. Comparing all-latitude fits with fits restricted to $|b|\ge20^\circ$ shows that most of the apparent magnitude-dependent residual originates in the dense low-latitude sky rather than in a residual calibration error. The sliding plate-constant model thus absorbs intra-tile position- and magnitude-dependent systematics while maintaining a consistent global alignment (Figure~\ref{fig:vector-fields}).

\section{The Gaia-aligned CatWISE2020 Position Table} \label{sec:catalog}

The recalibration produces a new set of CatWISE2020 positions anchored to Gaia-CRF3 at epoch J2015.4. The released table contains $1{,}890{,}715{,}640$ rows, one per CatWISE2020 source, and combines the original entries with the predicted positions \texttt{ra\_pred} and \texttt{dec\_pred}. For matched sources the native Gaia DR3 positions at J2016.0 are included for direct comparison. Where Gaia resolves several components of a blended CatWISE source, the highest-score counterpart is recorded, and the multiplicity enters the fit through the mate weights. The table is meant to supplement, not replace, the original catalog, which remains the reference for photometry and proper motions.

Table~\ref{tab:catalog-columns} lists the columns of the release. All positions are in degrees in the ICRS. Subtracting the original positions (\texttt{ra\_pm}, \texttt{dec\_pm}) from the predicted ones (\texttt{ra\_pred}, \texttt{dec\_pred}) gives the applied corrections; comparing \texttt{ra\_pred} with \texttt{ra\_gaia} gives the post-calibration residual once the epoch difference (J2016.0 versus J2015.4) is accounted for by propagating the Gaia positions. Gaia-related columns are set to NaN for sources without a counterpart. The columns \texttt{ra\_pred\_hq\_qsozpt} and \texttt{dec\_pred\_hq\_qsozpt} give the HQ-only position after subtraction of the per-tile median residuals of the quasars; they are provided for users who prefer the star-only frame with a quasar zero point, while \texttt{ra\_pred}/\texttt{dec\_pred} remain the main QSO+HQ solution. In the $1{,}651$ tiles without quasar references (Section~\ref{subsec:dependence}), these two zero-point columns are set to NaN.

To assess local reliability, three tile-level diagnostic columns are provided: \texttt{n\_ref\_tile}, \texttt{n\_ref\_qso\_tile}, and \texttt{degraded\_flag}. The last marks the $73$ tiles for which the correction did not improve the reference-star residuals (Section~\ref{subsec:qc}). Users working in dense or quasar-poor fields (Section~\ref{subsec:dependence}) should consult these columns before use. Three caveats apply. The residual scatter is dominated by the intrinsic random error of CatWISE2020. The corrections are defined at epoch J2015.4, so positions at other epochs should be propagated with the original proper motions. Finally, the table adds no new astrometry beyond the positions: proper motions and parallaxes should be taken from the original catalogs, and the magnitude columns are included only for convenience.

Two further limitations concern the uncertainties. The fit operates on the pixel coordinates \texttt{wx} and \texttt{wy}; CatWISE2020 tabulates a single positional uncertainty per source (\texttt{sigra\_pm}, \texttt{sigdec\_pm}), which we use as weights, but publishes no errors on the pixel coordinates that enter the plate solution. In addition, neighboring sources share the same grid models, so the formal covariance of the fit describes only the random part of the correction and would understate the error of an individual position. We therefore do not attach a per-source uncertainty to the released positions; the tile-level diagnostics and the empirical residual statistics of Section~\ref{sec:validation} are intended as the reliability metrics, and the $\sim 35$~mas single-source floor of CatWISE2020 remains the indicator of the achievable precision.

\begin{table}[htbp]
  \centering
  \small
  \caption{Columns of the Gaia-aligned CatWISE2020 position table.}
  \label{tab:catalog-columns}
  \begin{tabular}{lll}
    \hline
    Column & Unit & Description \\
    \hline
    \texttt{source\_name} & --- & CatWISE2020 source name \\
    \texttt{source\_id} & --- & CatWISE2020 unique identifier \\
    \texttt{gaia\_source\_id} & --- & Gaia DR3 source identifier (NaN if none) \\
    \texttt{ra\_pm} & deg & CatWISE2020 right ascension at J2015.4 \\
    \texttt{dec\_pm} & deg & CatWISE2020 declination at J2015.4 \\
    \texttt{ra\_gaia} & deg & Gaia DR3 right ascension (native epoch J2016.0) \\
    \texttt{dec\_gaia} & deg & Gaia DR3 declination (native epoch J2016.0) \\
    \texttt{ra\_pred} & deg & Recalibrated right ascension at J2015.4 \\
    \texttt{dec\_pred} & deg & Recalibrated declination at J2015.4 \\
    \texttt{ra\_pred\_hq\_qsozpt}  & deg & HQ-only RA after subtracting the per-tile QSO median \\
    \texttt{dec\_pred\_hq\_qsozpt} & deg & HQ-only Dec after subtracting the per-tile QSO median \\
    \texttt{w1mpro\_pm} & mag & CatWISE2020 W1 magnitude \\
    \texttt{w2mpro\_pm} & mag & CatWISE2020 W2 magnitude \\
    \texttt{phot\_g\_mean\_mag} & mag & Gaia DR3 G magnitude (NaN if none) \\
    \texttt{tile\_id} & --- & Tile identifier (\texttt{coadd\_id}) \\
    \texttt{n\_ref\_tile} & --- & Total number of reference stars (QSO+HQ) in the tile \\
    \texttt{n\_ref\_qso\_tile} & --- & Number of quasar reference stars in the tile \\
    \texttt{degraded\_flag} & --- & 1 if the tile is flagged as degraded \\
    \hline
  \end{tabular}
\end{table}

The recalibrated table will be available from the CDS/VizieR service upon publication.

\section{Discussion and Conclusions} \label{sec:discussion}

We have presented a sliding least-squares plate-constant recalibration of the CatWISE2020 positions using Gaia DR3 as the absolute reference. By fitting a $9\times9$ grid across all $18{,}240$ tiles---combining quasars for absolute anchoring and high-quality stars for density---the model directly corrects the original positions without prior empirical shifts.

\paragraph{Origin of systematics and comparison with prior corrections.}
The VSH analysis reveals that the original catalog suffered from substantial global misalignment (glide, rotation) and tile-to-tile inconsistencies. This stems from the unadjusted AllWISE-to-NEOWISE epochs \citep{Marocco2021} and the internal per-tile astrometric solutions. Previous corrections operate at different scales: \citet{Marocco2021} applied constant tile shifts, and \citet{Wang2025} fitted a global VSH model; neither models position-dependent residuals within a tile. Our spatially varying grid model, combined with explicit magnitude and color terms (Figure~\ref{fig:magnitude-color-dependence}), absorbs these localized variations, reducing the global glide from $94.83$ to $11.56$~mas and the global rotation from $40.54$ to $8.28$~mas, and leaving a binned median bias below $1.8$~mas for $14 < W_1 < 16$~mag.

\paragraph{Limitations and future prospects.}
Residual limitations remain in crowded regions such as the Galactic Plane, where a lack of quasar references constrains the model order and leaves median biases of up to $4.11$~mas in quasar-poor tiles. At the all-sky level, the catalog-level model leaves a global dipole of about $17$~mas in the QSO+HQ solution, compared with $42$/$39$~mas for the independent HQ-only solution. The QSO+HQ global dipole and local residuals are below the $35$~mas single-source floor, while the HQ-only dipoles are larger and provide a conservative upper bound.

These residuals are consistent with known WISE epoch and stacking systematics: both the pre-hibernation and the post-reactivation data are tied to the same 2MASS reference subset \citep{Eisenhardt2020}, but the NEOWISE images include corrections for the proper motions of those reference stars whereas the released pre-hibernation images do not, and residual epoch-dependent terms may also arise from stacking the twelve individual epoch coadds \citep{Meisner2018}. A conspicuous spoke-like pattern is visible in the residual maps of Figure~\ref{fig:validation-sky}. Several effects documented for the WISE data could contribute. WISE and NEOWISE scan the sky at an approximately fixed solar elongation, so the number of independent coverages, and hence the depth, varies across the sky; the twelve epoch coadds therefore enter the stack with unequal weights that vary with the scan geometry \citep{Marocco2021}. Each epoch also samples the sky with a different scan orientation, so residual per-epoch astrometric terms would project onto azimuthal structure in the stacked image. Finally, quasars and stars may respond differently to epoch-dependent terms: quasars are stationary, whereas the stellar frame relies on proper-motion corrections applied to the 2MASS reference stars in the NEOWISE images but not in the pre-hibernation AllWISE images \citep{Eisenhardt2020, Marocco2021}. In our solutions this difference appears as a spheroidal-dipole difference of up to $\sim6.5$~mas (Section~\ref{subsec:frame-orientation}). Because this analysis does not use per-epoch data, these contributions cannot be separated here.

Only positions are recalibrated: the model is defined at the median epoch J2015.4, and the $0.6$~yr offset to the Gaia epoch is absorbed by propagating the Gaia positions with their proper motions, so no proper motion or parallax is solved for the CatWISE sources themselves. Such a solution would require the twelve individual unWISE epoch coadds and a time-dependent plate model; together with Gaia DR4, it is left to future work, and would extend absolute proper-motion programs such as the Absolute Proper Motions Outside the Plane (APOP) \citep{Qi2015} into the mid-infrared.

In summary, by directly anchoring CatWISE2020 to Gaia-CRF3, this work provides a crucial bridge between the mid-infrared and optical reference frames. The recalibrated table and diagnostic statistics will be available from the CDS/VizieR service upon publication, extending the ICRS realization into the mid-infrared domain.

\begin{acknowledgments}
This work has made use of data from the European Space Agency (ESA) mission \textit{Gaia} (\href{https://www.cosmos.esa.int/gaia}{https://www.cosmos.esa.int/gaia}), processed by the \textit{Gaia} Data Processing and Analysis Consortium (DPAC, \href{https://www.cosmos.esa.int/web/gaia/dpac/consortium}{https://www.cosmos.esa.int/web/gaia/dpac/consortium}). Funding for the DPAC has been provided by national institutions, in particular the institutions participating in the \textit{Gaia} Multilateral Agreement. This publication makes use of data products from the Wide-field Infrared Survey Explorer, which is a joint project of the University of California, Los Angeles, and the Jet Propulsion Laboratory/California Institute of Technology, funded by the National Aeronautics and Space Administration, and from NEOWISE, a project of the Jet Propulsion Laboratory/California Institute of Technology and the University of Arizona, funded by the Planetary Science Division of the National Aeronautics and Space Administration.

The authors used an AI-based assistant during the preparation of this manuscript to refine the language and to assist with figure scripts and code checking. The tool used was DeepSeek (DeepSeek Harness). All content was reviewed, verified, and edited by the authors, who take full responsibility for the final manuscript.
\end{acknowledgments}

\clearpage
\bibliographystyle{apalike}
\bibliography{refs}

@ARTICLE{Marocco2021,
  author = {Marocco, F. and Eisenhardt, P. R. M. and Fowler, J. W. and others},
  title = "{The CatWISE2020 Catalog}",
  journal = {\apjs},
  year = 2021,
  volume = 253,
  number = 1,
  pages = {8},
  doi = {10.3847/1538-4365/abd8b3}}

@ARTICLE{Eisenhardt2020,
       author = {{Eisenhardt}, Peter R.~M. and {Marocco}, Federico and {Fowler}, John W. and {Meisner}, Aaron M. and others},
        title = "{The CatWISE Preliminary Catalog: Motions from WISE and NEOWISE Data}",
      journal = {\apjs},
         year = 2020,
       volume = {247},
       number = {2},
        pages = {69},
          doi = {10.3847/1538-4365/ab7f2a}}

@ARTICLE{Qi2015,
       author = {{Qi}, Zhaoxiang and {Yu}, Yong and {Bucciarelli}, Beatrice and {Lattanzi}, Mario G. and {Smart}, Richard L. and {Spagna}, Alessandro and {McLean}, Brian J. and {Tang}, Zhenghong and {Jones}, Hugh R.~A. and {Morbidelli}, Roberto and {Nicastro}, Luciano and {Vecchiato}, Alberto},
        title = "{Absolute Proper Motions Outside the Plane (APOP)---A Step Toward the GSC2.4}",
      journal = {\aj},
         year = 2015,
       volume = {150},
       number = {4},
        pages = {137},
          doi = {10.1088/0004-6256/150/4/137}}

@ARTICLE{Marrese2019,
       author = {{Marrese}, P.~M. and {Marinoni}, S. and {Fabrizio}, M. and {Altavilla}, G.},
        title = "{Gaia Data Release 2. Cross-match with external catalogues: algorithms and results}",
      journal = {\aap},
         year = 2019,
       volume = {621},
        pages = {A144},
          doi = {10.1051/0004-6361/201834142}}

@ARTICLE{Marrese2017,
       author = {{Marrese}, P.~M. and {Marinoni}, S. and {Fabrizio}, M. and {Giuffrida}, G.},
        title = "{Gaia Data Release 1. Cross-match with external catalogues. Algorithm and results}",
      journal = {\aap},
         year = 2017,
       volume = {607},
        pages = {A105},
          doi = {10.1051/0004-6361/201730965}}

@ARTICLE{GaiaCollaboration2023,
       author = {{Gaia Collaboration} and {Vallenari}, A. and {Brown}, A.~G.~A. and {Prusti}, T. and {de Bruijne}, J.~H.~J. and {Arenou}, F. and {Babusiaux}, C. and {Biermann}, M. and {Creevey}, O.~L. and {Ducourant}, C. and {et al.}},
        title = "{Gaia Data Release 3. Summary of the content and survey properties}",
      journal = {\aap},
         year = 2023,
       volume = {674},
        pages = {A1},
          doi = {10.1051/0004-6361/202243940}}

@ARTICLE{Lindegren2021,
       author = {{Lindegren}, L. and {Klioner}, S.~A. and {Hern{\'a}ndez}, J. and {Bombrun}, A. and {Ramos-Lerate}, M. and {et al.}},
        title = "{Gaia Early Data Release 3. The astrometric solution}",
      journal = {\aap},
         year = 2021,
       volume = {649},
        pages = {A2},
          doi = {10.1051/0004-6361/202039709}}

@ARTICLE{Pineau2011,
       author = {{Pineau}, F.-X. and {Motch}, C. and {Carrera}, F. and {Della Ceca}, R. and {Derri{\`e}re}, S. and {Michel}, L. and {Schwope}, A. and {Watson}, M.~G.},
        title = "{Cross-correlation of the 2XMMi catalogue with Data Release 7 of the Sloan Digital Sky Survey}",
      journal = {\aap},
         year = 2011,
       volume = {527},
        pages = {A126},
          doi = {10.1051/0004-6361/201015141}}

@ARTICLE{Schlafly2019,
       author = {{Schlafly}, Edward F. and {Meisner}, Aaron M. and {Green}, Gregory M.},
        title = "{The unWISE Catalog: Two Billion Infrared Sources from Five Years of WISE Imaging}",
      journal = {\apjs},
         year = 2019,
       volume = {240},
       number = {2},
        pages = {30},
          doi = {10.3847/1538-4365/aafbea}}

@ARTICLE{Meisner2019,
       author = {{Meisner}, A.~M. and {Lang}, D. and {Schlafly}, E.~F. and {Schlegel}, D.~J.},
        title = "{unWISE Coadds: The Five-year Data Set}",
      journal = {\pasp},
         year = 2019,
       volume = {131},
       number = {1006},
        pages = {124504},
          doi = {10.1088/1538-3873/ab3df4}}

@ARTICLE{Gorski2005,
       author = {{G{\'o}rski}, K.~M. and {Hivon}, E. and {Banday}, A.~J. and {Wandelt}, B.~D. and {Hansen}, F.~K. and {Reinecke}, M. and {Bartelmann}, M.},
        title = "{HEALPix: A Framework for High-Resolution Discretization and Fast Analysis of Data Distributed on the Sphere}",
      journal = {\apj},
         year = 2005,
       volume = {622},
       number = {2},
        pages = {759-771},
          doi = {10.1086/427976}}

@ARTICLE{Wu2024,
       author = {{Wu}, Q. and {Scialpi}, M. and {Liao}, S. and {Mannucci}, F. and {Qi}, Z.},
        title = "{DULAG: A DUal and Lensed AGN candidate catalog with the Gaia multipeak method}",
      journal = {\aap},
         year = 2024,
       volume = {692},
        pages = {A154},
          doi = {10.1051/0004-6361/202452291}}

@ARTICLE{Mignard2012,
       author = {{Mignard}, F. and {Klioner}, S.},
        title = "{Analysis of astrometric catalogues with vector spherical harmonics}",
      journal = {\aap},
         year = 2012,
       volume = {547},
        pages = {A59},
          doi = {10.1051/0004-6361/201219927}}

@ARTICLE{Charlot2020,
       author = {{Charlot}, P. and {Jacobs}, C.~S. and {Gordon}, D. and {Lambert}, S. and {de Witt}, A. and {B{\"o}hm}, J. and {Fey}, A.~L. and {et al.}},
        title = "{The third realization of the International Celestial Reference Frame by very long baseline interferometry}",
      journal = {\aap},
         year = 2020,
       volume = {644},
        pages = {A159},
          doi = {10.1051/0004-6361/202038368}}

@ARTICLE{Wright2010,
       author = {{Wright}, Edward L. and {Eisenhardt}, Peter R.~M. and {Mainzer}, Amy K. and {Ressler}, Michael E. and {Cutri}, Roc M. and {et al.}},
        title = "{The Wide-field Infrared Survey Explorer (WISE): Mission Description and Initial On-orbit Performance}",
      journal = {\aj},
         year = 2010,
       volume = {140},
       number = {6},
        pages = {1868-1881},
          doi = {10.1088/0004-6256/140/6/1868}}

@ARTICLE{Mainzer2014,
  author = {{Mainzer}, A. and {Bauer}, J. and {Cutri}, R.~M. and {Grav}, T. and {Masiero}, J. and
            {Wright}, E. and {Nugent}, C. and {Stevenson}, R. and {Fabinsky}, B.},
  title = "{Initial Performance of the NEOWISE Reactivation Mission}",
  journal = {\apj},
  year = 2014, volume = {792}, pages = {30},
  doi = {10.1088/0004-637X/792/1/30}}

@ARTICLE{Wang2025,
       author = {{Wang}, Z.-W. and {Liu}, J.-C. and {Liu}, N. and {Zhu}, Z. and {Yao}, J. and {Huda}, I. N. and {Zhang}, X.-X. and {Yu}, H.-F.},
        title = "{An infrared celestial reference frame realized by the CatWISE2020 catalog}",
      journal = {\aap},
         year = 2025,
       volume = {704},
        pages = {A136},
          doi = {10.1051/0004-6361/202556271}}

@ARTICLE{Meisner2020,
       author = {{Meisner}, Aaron M. and {Caselden}, Dan and {Kirkpatrick}, J. Davy and {Marocco}, Federico and {Gelino}, Christopher R. and {Cushing}, Michael C. and {Eisenhardt}, Peter R.~M. and {Wright}, Edward L. and {et al.}},
        title = "{Expanding the Y Dwarf Census with Spitzer Follow-up of the Coldest CatWISE Solar Neighborhood Discoveries}",
      journal = {\apj},
         year = 2020,
       volume = {889},
       number = {2},
        pages = {74},
          doi = {10.3847/1538-4357/ab6215}}

@ARTICLE{Secrest2021,
       author = {{Secrest}, Nathan J. and {von Hausegger}, Sebastian and {Rameez}, Mohamed and {Mohayaee}, Roya and {Sarkar}, Subir and {Colin}, Jacques},
        title = "{A Test of the Cosmological Principle with Quasars}",
      journal = {\apjl},
         year = 2021,
       volume = {908},
       number = {2},
        pages = {L51},
          doi = {10.3847/2041-8213/abdd40}}

@ARTICLE{Tiwari2023,
       author = {{Tiwari}, Prabhakar and {Zhao}, Gong-Bo and {Nusser}, Adi},
        title = "{The Clustering Properties of AGNs/Quasars in CatWISE2020 Catalog}",
      journal = {\apj},
         year = 2023,
       volume = {943},
       number = {2},
        pages = {116},
          doi = {10.3847/1538-4357/acacf8}}

@book{Tikhonov1977,
       author = {{Tikhonov}, A.~N. and {Arsenin}, V.~Y.},
        title = "{Solutions of Ill-Posed Problems}",
         year = 1977,
     publisher = {Winston},
      address = {New York}
}

@ARTICLE{Kota2022,
       author = {{Kota}, Tarun and {Kirkpatrick}, J. Davy and {Caselden}, Dan and {Marocco}, Federico and {Schneider}, Adam C. and {Gagn{\'e}}, Jonathan and {Faherty}, Jacqueline K. and {Meisner}, Aaron M. and {Kuchner}, Marc J. and {Casewell}, Sarah and {Kacholia}, Kanishk and {Bickle}, Tom and {Beaulieu}, Paul and {Colin}, Guillaume and {Hamlet}, Leslie K. and {Sch{\"u}mann}, J{\"o}rg and {Tanner}, Christopher and {Backyard Worlds: Planet 9 Collaboration}},
        title = "{Discovery of 16 New Members of the Solar Neighborhood Using Proper Motions from CatWISE2020}",
      journal = {\aj},
         year = 2022,
       volume = {163},
       number = {3},
        pages = {116},
          doi = {10.3847/1538-3881/ac4713}}

@ARTICLE{Ding2025,
       author = {{Ding}, Ye and {Liao}, Shilong and {Qi}, Zhaoxiang and {Wu}, Qiqi and {Xu}, Qi and {Zhu}, Keyu},
        title = "{Refining the Gaia DR3 parallax zero-point: a hybrid approach combining Global Parametric Correction with Local Refinement}",
      journal = {\mnras},
         year = 2026,
       volume = {550},
       number = {1},
        pages = {stag1115},
          doi = {10.1093/mnras/stag1115}}

@ARTICLE{Fu2021,
       author = {{Fu}, Yuming and {Wu}, Xue-Bing and {Yang}, Qian and {Brown}, Anthony G.~A. and {Feng}, Xiaotong and {Ma}, Qinchun and {Li}, Shuyan},
        title = "{Finding Quasars behind the Galactic Plane. I. Candidate Selections with Transfer Learning}",
      journal = {\apjs},
         year = 2021,
       volume = {254},
       number = {1},
        pages = {6},
          doi = {10.3847/1538-4365/abe85e}}

@ARTICLE{Fu2022,
       author = {{Fu}, Yuming and {Wu}, Xue-Bing and {Jiang}, Linhua and {Zhang}, Yanxia and {Huo}, Zhi-Ying and {Ai}, Y.~L. and {Yang}, Qian and {Ma}, Qinchun and {Feng}, Xiaotong and {Joshi}, Ravi and et al.},
        title = "{Finding Quasars behind the Galactic Plane. II. Spectroscopic Identifications of 204 Quasars at {\ensuremath{\mid}}b{\ensuremath{\mid}} $<$ 20{\textdegree}}",
      journal = {\apjs},
         year = 2022,
       volume = {261},
       number = {2},
        pages = {32},
          doi = {10.3847/1538-4365/ac7f3e}}

@ARTICLE{Huo2025,
       author = {{Huo}, Zhi-Ying and {Fu}, Yuming and {Huang}, Yang and {Yuan}, Haibo and {Wu}, Xue-Bing and {Xiang}, Maosheng and {Liu}, Xiao-Wei and {Lyu}, Bing and {Wu}, Hao and {Li}, Jian and et al.},
        title = "{Finding Quasars behind the Galactic Plane. III. Spectroscopic Identifications of {\ensuremath{\sim}}1300 New Quasars at {\ensuremath{\mid}}b{\ensuremath{\mid}} {\ensuremath{\leq}} 20{\textdegree} from LAMOST DR10}",
      journal = {\apjs},
         year = 2025,
       volume = {278},
       number = {1},
        pages = {6},
          doi = {10.3847/1538-4365/adba52}}

@ARTICLE{Meisner2018,
       author = {{Meisner}, A.~M. and {Lang}, D. and {Schlegel}, D.~J.},
        title = "{Time-resolved WISE/NEOWISE Coadds}",
      journal = {\aj},
         year = 2018,
       volume = {156},
       number = {2},
        pages = {69},
          doi = {10.3847/1538-3881/aacbcd}}

@ARTICLE{Zacharias2013,
        author = {{Zacharias}, N. and {Finch}, C.~T. and {Girard}, T.~M. and {Henden}, A. and {Bartlett}, J.~L. and {Monet}, D.~G. and {Zacharias}, M.~I.},
        title = "{The Fourth US Naval Observatory CCD Astrograph Catalog (UCAC4)}",
        journal = {\aj},
        year = 2013,
        volume = {145},
        number = {2},
        pages = {44},
        doi = {10.1088/0004-6256/145/2/44}}

@ARTICLE{Hampel1974,
  author = {{Hampel}, F.~R.},
  title = "{The Influence Curve and Its Role in Robust Estimation}",
  journal = {Journal of the American Statistical Association},
  year = 1974, volume = {69}, number = {346}, pages = {383--393},
  doi = {10.1080/01621459.1974.10482962}}

@ARTICLE{Beers1990,
  author = {{Beers}, T.~C. and {Flynn}, K. and {Gebhardt}, K.},
  title = "{Measures of location and scale for velocities in clusters of galaxies. A robust approach}",
  journal = {\aj}, year = 1990, volume = {100}, pages = {32},
  doi = {10.1086/115487}}

@ARTICLE{Rousseeuw1993,
  author = {{Rousseeuw}, P.~J. and {Croux}, C.},
  title = "{Alternatives to the Median Absolute Deviation}",
  journal = {Journal of the American Statistical Association},
  year = 1993, volume = {88}, number = {424}, pages = {1273--1283},
  doi = {10.1080/01621459.1993.10476408}}
\end{document}